\documentclass[conference]{IEEEtran}
\IEEEoverridecommandlockouts

\usepackage[protrusion=false]{microtype}
\usepackage{cite}
\usepackage{amsmath,amssymb,amsfonts}
\usepackage{algorithmic}
\usepackage{graphicx}
\usepackage{booktabs}
\usepackage{capt-of}
\usepackage{placeins}
\usepackage{textcomp}
\usepackage{xcolor}
\usepackage[normalem]{ulem}

\def\BibTeX{{\rm B\kern-.05em{\sc i\kern-.025em b}\kern-.08em
    T\kern-.1667em\lower.7ex\hbox{E}\kern-.125emX}}
\newif\ifshowchanges
\showchangesfalse
\definecolor{reviewblue}{RGB}{0,0,139}
\definecolor{reviewred}{RGB}{145,0,0}
\ifshowchanges
  
  \providecommand{\DIFdel}[1]{{\color{reviewred}\sout{#1}}}
\else
  
  \providecommand{\DIFdel}[1]{}
\fi

\AddToHookNext{shipout/foreground}{%
  \put(49bp,-738bp){\makebox(0,0)[lt]{%
    \parbox[t]{514bp}{\normalfont\fontsize{7.5pt}{9pt}\selectfont\raggedright
      \textcopyright{} 2026 IEEE. Personal use of this material is permitted.
      Permission from IEEE must be obtained for all other uses, in any current or future media,
      including reprinting/republishing this material for advertising or promotional purposes,
      creating new collective works, for resale or redistribution to servers or lists,
      or reuse of any copyrighted component of this work in other works.\par}}}%
}

\begin{document}

\title{Evaluating the Intelligibility-Articulatory Fidelity Trade-Off in Speaker-Dependent Articulatory Copy Synthesis
\thanks{This research was supported by the Flemish Government through the Research Foundation – Flanders (FWO), under an FWO PhD Fellowship Strategic Basic Research, grant number 1SAC426N.}
}

\author{
\IEEEauthorblockN{Henry Graf\'e \qquad Vipul Arora \qquad Hugo Van hamme}
\IEEEauthorblockA{
\textit{Department of Electrical Engineering--ESAT, KU Leuven}\\
Belgium \\
henry.grafe@kuleuven.be, vipul.arora@kuleuven.be, hugo.vanhamme@kuleuven.be
}
}

\maketitle

\begin{abstract}

Articulatory copy synthesis (ACS) is the task of reproducing a target utterance by estimating controls for an articulatory speech synthesizer. When these controls are intended for articulatory analysis, intelligible resynthesis is not sufficient: acoustic-to-articulatory inversion is one-to-many, and inferred articulatory trajectories may differ from a speaker's measured movements. We study this issue in speaker-dependent VocalTractLab-based ACS on the Haskins Production Rate Comparison corpus, which includes speech and electromagnetic articulography (EMA) recordings. Building on an iterative acoustic-to-articulatory inversion framework, we train an encoder to predict motor trajectories and speaker anatomy from mel-spectrograms, and add an articulatory-to-acoustic decoder that provides a frozen differentiable acoustic loss during a second training phase at each iteration. With a moderate decoder acoustic-loss weight, decoder-guided training reduces ASR WER from 74.7\% to 43.9\%, increases STOI from 0.719 to 0.815, and lowers MCD from 7.024 to 5.771 relative to an encoder-only Conformer baseline, while mean EMA correlation decreases from 0.289 to 0.260. A sweep over the decoder acoustic-loss weight suggests a trade-off between improved intelligibility and reduced agreement with measured EMA trajectories. EMA recording-site analysis further shows that this degradation is concentrated in specific tracking dimensions. These results show that ACS should be evaluated jointly for acoustic fidelity, lexical intelligibility, and articulatory agreement.

\end{abstract}


\section{Introduction}

Articulatory copy synthesis (ACS) aims to reproduce a natural utterance by estimating the control parameters of an articulatory speech synthesizer and using them to generate a synthetic copy of the original signal. In VocalTractLab (VTL), these controls specify the configuration and motion of a three-dimensional vocal-tract model \cite{vocaltractlab}. In recent VTL-based ACS systems, the control parameters have been estimated either by search-based analysis-by-synthesis methods \cite{gao19_genetic} or by neural models trained to predict articulatory controls for copy synthesis \cite{gao24_acs_crnn}. Beyond acoustic resynthesis, ACS is attractive because the inferred controls provide a production-oriented representation of speech, an estimate of the articulatory movements that could have generated the observed utterance.

Such inferred articulatory trajectories are useful in several speech-science, speech-technology, and clinical settings, such as ASR/TTS analysis, accent modification, pronunciation training, rehabilitation of speech-motor disorders, and silent-speech interfaces \cite{parrot20_interspeech,ghosh11_jasa_asr,aryal16_interspeech,sivaraman17_interspeech,mcghee23_slate,katz99_ema_treatment,denby10_speechcomm}. These applications motivate ACS systems that, beyond producing plausible audio, predict inferred trajectories that should also be faithful to the speaker's measured articulatory motion.

The latter requirement is difficult to satisfy, because acoustic-to-articulatory inversion is intrinsically underdetermined. The articulatory-to-acoustic mapping is many-to-one: different vocal-tract configurations or articulatory trajectories can lead to very similar acoustic signals \cite{ghosh10_jasa,qin07_interspeech}. Consequently, an analysis-by-synthesis system can match the acoustics of an utterance, while recovering articulatory trajectories that differ from the trajectories used by the original speaker \cite{richmond03_csl}. A trajectory may be acoustically effective without being physiologically faithful.

Evaluation of ACS therefore has to distinguish between acoustic output quality and articulatory fidelity. Acoustic metrics such as mel-cepstral distortion (MCD) and Short-Time Objective Intelligibility (STOI) are useful for measuring signal-level similarity or objective intelligibility-related quality of the synthesized waveform \cite{mcd,stoi}. ASR-based word error rate (WER) also provides a complementary downstream test of whether the synthesized utterance preserves the intended linguistic content \cite{mcghee24_interspeech}. However, WER remains an acoustic-output metric: it only evaluates the quality of an utterance synthesized using the inferred articulatory trajectories, not the trajectories themselves. When synchronized articulatory recordings are available, direct comparison with electromagnetic articulography (EMA) using root-mean-square error or Pearson correlation remains a standard way to evaluate recovered trajectories \cite{parrot20_interspeech,sun22c_interspeech}. In this paper, we therefore treat MCD, STOI, ASR WER, and EMA correlation as complementary rather than interchangeable criteria.

In this work, we build on the VTL-based extension of the Embodied Joint Embedding (EmJEm) framework proposed by Sun et al. \cite{sun22b_interspeech,sun22c_interspeech}. This line of work is a strong baseline for unsupervised acoustic-to-articulatory inversion because it combines an articulatory inference network with a physical articulatory synthesizer, reports strong resynthesis quality, and directly compares the inferred trajectories with HPRC EMA recordings \cite{hprc,sun22c_interspeech}. In our speaker-dependent ACS experiments, however, we observe low intelligibility of the utterances synthesized by their systems as measured by ASR WER, compared with the TensorTract 2 reference system \cite{tensortract2}.

To address this limitation, we investigate a decoder-guided extension of the baseline ACS framework. The proposed method uses an articulatory-to-acoustic decoder to encourage inferred articulatory trajectories to retain the linguistic information needed to reconstruct recognizable speech. As shown in Sec.~\ref{sec:results}, this objective substantially improves ASR-based intelligibility of the synthesized utterances. At the same time, we observe that the trajectories produced by the decoder-guided system have lower correlation with measured EMA trajectories than those produced by the baseline. This result is consistent with the one-to-many nature of the inversion problem: optimizing for recognizability can move the solution toward articulatory trajectories that are acoustically effective but less faithful to the speaker's measured articulation. In this setting, this work thus suggests a trade-off between intelligibility of the resynthesis and articulatory faithfulness of the trajectories.

The contributions of this paper are threefold. First, we evaluate speaker-dependent ACS under both acoustic/intelligibility metrics and direct EMA-based articulatory metrics. Second, we show that an articulatory-to-acoustic decoder can improve ASR-based intelligibility in iterative speaker-dependent VTL ACS with jointly inferred anatomy. Third, we show that improvements in synthesized-speech intelligibility can coincide with reduced agreement with measured EMA trajectories. This positions decoder guidance not as a guaranteed articulatory-improvement mechanism, but as a way to expose and quantify the observed intelligibility/articulatory-fidelity trade-off. These findings caution against evaluating ACS systems solely by the intelligibility of their synthesized speech when the intended use case is recovery of faithful articulatory trajectories.

\section{Related Work}
\label{sec:related}
Various approaches have been developed to infer articulatory trajectories from speech for faithful resynthesis, both in speaker-dependent and speaker-independent settings.

Krug et al. \cite{tensortract1,tensortract2} developed a procedure to generate pseudo-babble data with the articulatory synthesizer VocalTractLab (VTL) \cite{vocaltractlab}. They train a model on pairs of articulatory trajectories and generated speech, and show that the resulting model can infer articulatory trajectories for real utterances that lead to faithful resynthesis. Unlike our work, these methods do not use the anatomy parameters of VTL for speaker-adapted copy synthesis.

Deterministic Policy Gradient methods have also been explored for unsupervised acoustic-to-articulatory inversion \cite{shibata21_dpg}. Unlike this line of work, we do not cast the encoder as a reinforcement-learning policy or train a critic. Instead, VTL is used to generate paired synthetic supervision, and the learned decoder supplies a differentiable acoustic surrogate during encoder training. 

Sun et al. \cite{sun22b_interspeech,sun22c_interspeech} developed and extended the Embodied Joint Embedding (EmJEm) framework for articulatory copy synthesis. Their approach uses an iterative procedure alternating synthesis and training steps to train a model that predicts articulatory trajectories and anatomy parameters leading to faithful resynthesis of utterances from unseen speakers. Our work builds on this system by adding an acoustic loss provided by an articulatory-to-acoustic decoder trained at each iteration together with the acoustic-to-articulatory encoder. In addition, Sun et al. \cite{sun22b_interspeech,sun22c_interspeech} measure the correlation between inferred articulatory trajectories and measured electromagnetic articulography (EMA) trajectories, showing improved correlations compared with their baselines. In this work, we identify a limitation of these systems: although the resynthesized utterances obtain favorable short-time objective intelligibility and mel-cepstral distortion scores, we find that they can still have high word error rate (WER), showing limited intelligibility under an ASR-based evaluation.

Gao et al. \cite{gao24_acs_crnn} developed a system for articulatory copy synthesis (ACS) by resynthesizing utterances from the Kiel Corpus \cite{kiel_corpus}. Their system uses phoneme segmentations to generate VTL gestural scores, thereby creating a dataset of articulatory trajectories paired with synthesized utterances. They then train an acoustic-to-articulatory model on this dataset and evaluate it with prediction error and correlation with the articulatory trajectories, as well as WER. Like Gao et al. \cite{gao24_acs_crnn}, we use an articulatory-to-acoustic decoder. However, our setting involves sampling--synthesis--training iterations in which the decoder is retrained at each iteration and is then frozen when coupled with the acoustic-to-articulatory encoder for training with the acoustic loss.

\begin{figure*}[t]
    \centering
    \includegraphics[width=\textwidth]{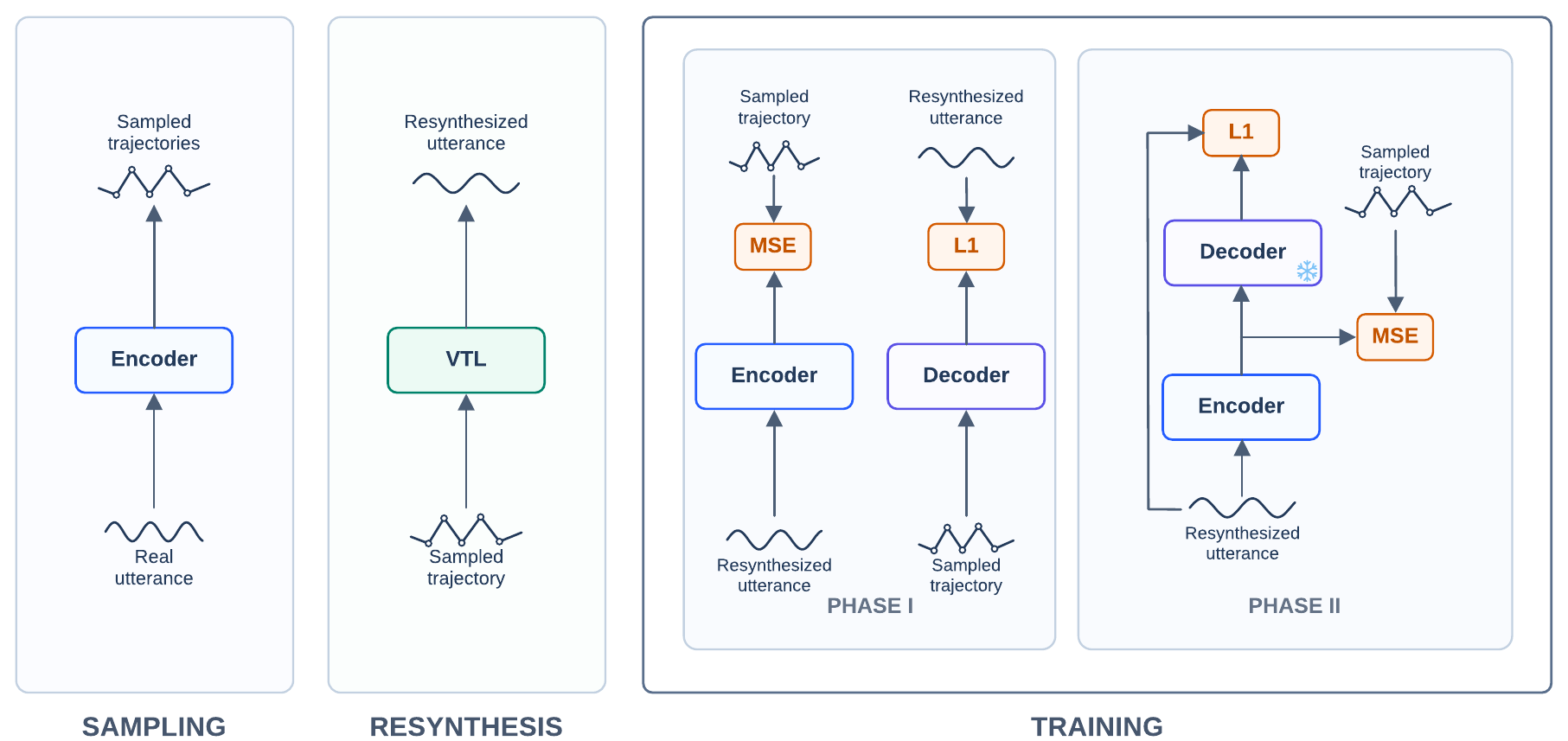}
    \caption{Overview of the iterative sampling, resynthesis, and training procedure. The encoder infers articulatory trajectories from real utterances, VTL resynthesizes speech from the sampled trajectories, and the generated trajectory--speech pairs are used to train the encoder and decoder, with the decoder frozen during the second training phase.}
    \label{fig:system}
\end{figure*}

\section{Method}

\subsection{Overview}

Our method builds on the Embodied Joint Embedding framework developed by Sun et al. \cite{sun22b_interspeech,sun22c_interspeech}. We train the system through a series of iterations, each consisting of a sampling step, a synthesis step, and a training step. The system contains two models. The first is an acoustic-to-articulatory encoder $E_\theta: \mathbf{x} \mapsto (\mathbf{z},\mathbf{a})$, which takes the mel-spectrogram of an utterance $\mathbf{x}$ as input and outputs both the speaker anatomy vector $\mathbf{a}$ and the articulatory motor-parameter sequence $\mathbf{z}$ of the utterance. The second is an articulatory-to-acoustic decoder $D_\psi:(\mathbf{z},\mathbf{a}) \mapsto \mathbf{x}$, which performs the reverse operation: it takes the articulatory motor sequence and the anatomy vector as input and predicts the spectrogram of the utterance that VTL would synthesize. We represent VTL followed by acoustic feature extraction as the non-differentiable forward operator $F$. The decoder acts as a differentiable surrogate of this forward acoustic-feature mapping, enabling the inclusion of an acoustic regularization loss during training.

\newpage
\subsection{Sampling and Synthesis}

The encoder's parameters are randomly initialized before the first sampling step. In the sampling step, we pass real training utterances through the encoder and predict the corresponding articulatory trajectories and anatomy vectors.

While Sun et al. \cite{sun22b_interspeech,sun22c_interspeech} add noise to the inferred articulatory trajectories, we add it only during the first five iterations.

In the synthesis step, the inferred articulatory trajectories and anatomy vectors are fed to the VTL synthesizer, and synthesized utterances corresponding to the sampled articulatory trajectories are generated. In other words, at iteration $k$, for each real training utterance $\mathbf{x}_i$, we encode and resynthesize it using

\begin{equation}
(\tilde{\mathbf{z}}_i,\tilde{\mathbf{a}}_i)=E_{\theta_k}(\mathbf{x}_i),\qquad
\tilde{\mathbf{x}}_i=F(\tilde{\mathbf{z}}_i,\tilde{\mathbf{a}}_i).
\label{eq:synthesis_tuple}
\end{equation}

\noindent The synthetic triple $(\tilde{\mathbf{x}}_i,\tilde{\mathbf{z}}_i,\tilde{\mathbf{a}}_i)$ is then treated as supervised data, and added to a dataset used for the next training step. This dataset is a rolling accumulation of generated utterances from previous iterations: at each iteration, we drop a fraction $\gamma$ of the utterances generated in previous iterations and add the newly generated utterances.

\subsection{Training}
\label{subsec:methods_training}

The retained synthetic training set at iteration $k$ is
\begin{equation}
\mathcal{D}^{(k)}
=
\left\{
\left(
\tilde{\mathbf{x}}^{(k)}_i,
\tilde{\mathbf{z}}^{(k)}_i,
\tilde{\mathbf{a}}^{(k)}_i
\right)
\right\}_{i=1}^{N_k},
\end{equation}
where $\tilde{\mathbf{x}}^{(k)}_i$ is the mel-spectrogram of a synthesized utterance, $\tilde{\mathbf{z}}^{(k)}_i$ is the corresponding VTL motor trajectory, $\tilde{\mathbf{a}}^{(k)}_i$ is the anatomy vector, and $N_k$ is the number of retained examples after dataset dropout. The superscript $(k)$ denotes the retained training set used at iteration $k$, not necessarily samples generated only at iteration $k$. Let $T_i$ denote the number of valid, non-padded frames in utterance $i$, and let $d_z$, $d_a$, and $d_x$ denote the dimensions of the motor trajectory, anatomy vector, and mel-spectrogram frames, respectively.

In the training step, we train the models in two consecutive phases. In the first phase, the acoustic-to-articulatory encoder and the articulatory-to-acoustic decoder are trained separately. The encoder is trained to predict the articulatory trajectories and anatomy vector from the spectrogram of a synthesized utterance. We define the normalized motor-trajectory loss as
\begin{align}
\mathcal{L}_{z}^{(1,k)}(\theta)
&=
\frac{1}{d_z\sum_{i=1}^{N_k} T_i}
\sum_{i=1}^{N_k}
\sum_{t=1}^{T_i}
\left\|
E_\theta^{z}(\tilde{\mathbf{x}}^{(k)}_i)_t
-
\tilde{\mathbf{z}}^{(k)}_{i,t}
\right\|_2^2,
\end{align}
and the normalized anatomy-vector loss as
\begin{align}
\mathcal{L}_{a}^{(1,k)}(\theta)
&=
\frac{1}{N_k d_a}
\sum_{i=1}^{N_k}
\left\|
E_\theta^{a}(\tilde{\mathbf{x}}^{(k)}_i)
-
\tilde{\mathbf{a}}^{(k)}_i
\right\|_2^2 .
\end{align}
The phase-I encoder objective is then
\begin{equation}
\mathcal{L}_{E}^{(1,k)}(\theta)
=
\mathcal{L}_{z}^{(1,k)}(\theta)
+
\lambda^{(1)}_a
\mathcal{L}_{a}^{(1,k)}(\theta).
\label{eq:phase1_encoder}
\end{equation}

The decoder is trained to predict the spectrogram of the synthesized utterance from the articulatory trajectories and anatomy vector with a normalized $\ell_1$ loss:
\begin{align}
\mathcal{L}_{D}^{(1,k)}(\psi)
&=
\frac{1}{d_x\sum_{i=1}^{N_k} T_i}
\sum_{i=1}^{N_k}
\sum_{t=1}^{T_i}\!
\left\|
D_\psi\!
\left(
\tilde{\mathbf{z}}^{(k)}_i,
\tilde{\mathbf{a}}^{(k)}_i
\right)_t
-
\tilde{\mathbf{x}}^{(k)}_{i,t}
\right\|_1 .
\label{eq:phase1_decoder}
\end{align}
Thus, the decoder is trained to emulate the VTL synthesis process and acts as a differentiable surrogate of VTL. Phase I trains the encoder to reproduce the decoder's training inputs, limiting distribution shift in phase II.

In the second phase, the decoder weights are frozen, and the encoder and decoder are coupled. Let $D_{\psi_k^\star}$ denote the decoder obtained after phase-I training at iteration $k$. We reuse the normalized motor-trajectory and anatomy-vector losses, denoted $\mathcal{L}_{z}^{(2,k)}$ and $\mathcal{L}_{a}^{(2,k)}$, and define the decoder-based acoustic loss as
\begin{align}
\mathcal{L}_{x}^{(2,k)}(\theta)
&=
\frac{1}{d_x\sum_{i=1}^{N_k} T_i}
\sum_{i=1}^{N_k}\!
\sum_{t=1}^{T_i}\!
\left\|
D_{\psi_k^\star}\!\left(
E_\theta(\tilde{\mathbf{x}}^{(k)}_i)
\right)_t
-
\tilde{\mathbf{x}}^{(k)}_{i,t}
\right\|_1 .
\end{align}
The phase-II encoder objective is then the weighted sum
\begin{equation}
\mathcal{L}_{E}^{(2,k)}(\theta)
=
\mathcal{L}_{z}^{(2,k)}(\theta)
+
\lambda^{(2)}_a
\mathcal{L}_{a}^{(2,k)}(\theta)
+
\lambda^{(2)}_x
\mathcal{L}_{x}^{(2,k)}(\theta).
\label{eq:phase2_loss}
\end{equation}
Each component loss is already averaged over its relevant dimensions and valid frames, so no additional normalization is applied to the final weighted sum. The scalar $\lambda^{(2)}_x$ controls the strength of the decoder-based acoustic regularization. When $\lambda^{(2)}_x=0$, the acoustic term is removed from this second phase of training, making this setting a no-acoustic-loss ablation of the proposed training procedure.

The encoder is therefore updated from two training signals: direct prediction of the articulatory trajectories and anatomy vector, and acoustic prediction through the frozen decoder. This encourages the predicted articulatory trajectories to lead to faithful resynthesis at the acoustic level. As discussed by Gao et al. \cite{gao24_acs_crnn}, the decoder term penalizes articulatory errors according to their predicted acoustic consequence rather than only their Euclidean distance in the articulatory control space.

The use of a decoder for an additional acoustic loss is related to prior work \cite{tensortract2} and \cite{gao24_acs_crnn}. Our contribution is its integration into iterative speaker-dependent VTL ACS with jointly inferred anatomy, rather than the acoustic loss or frozen decoder alone.

At the end of the training step, the weights of the encoder and decoder are checkpointed. These checkpoints are used for the sampling step of the next iteration and to initialize the training step of the next iteration.

\section{Experimental Setup}

\subsection{Dataset}

We train and test our models on the Haskins Production Rate Comparison (HPRC) dataset \cite{hprc}. HPRC contains utterances from eight English speakers, four male and four female, accompanied by EMA recordings. Following Sun et al. \cite{sun22c_interspeech}, we split the dataset into train, development, and test sets of 10292, 1292, and 1284 utterances and 5.26 h, 0.65 h and 0.65 h, respectively. Like \cite{sun22c_interspeech}, we also trim silences at the edges of each utterance.

During our experiments, we observed that the synthesizer tried to mimic the background noise in the utterances of the dataset. This phenomenon was already observed in other works \cite{tensortract2}. In order to address this issue, we pass each utterance through the DeepFilterNet 3 \cite{deepfilternet3} speech denoiser and train on the denoised utterances. Since the evaluation metrics aim to evaluate the reconstruction quality of an input utterance, and that we input denoised utterances to the system, we also use the denoised version of the utterances of the test set as ground truth during evaluation. All systems use identical preprocessing. 

\subsection{Model Architecture and Training Hyperparameters}

For the sampling and training hyperparameters of each iteration, we use a per-iteration dataset dropout rate of $\gamma=0.33$, following \cite{sun22c_interspeech}. For the first 5 iterations, we add noise to the sampled trajectories with standard deviation $\sigma=0.5$ and per-iteration decay of the standard deviation $\gamma_{\sigma}=0.98$, followed by low-pass filtering. We use a 101-tap windowed-sinc FIR low-pass filter with a 20 Hz cutoff at a 100 Hz motor sampling rate. At the training step of each iteration (see Sec. ~\ref{subsec:methods_training}), we train the encoder and decoder for 10 epochs during phase 1 and train the coupled encoder--decoder system for 10 epochs during phase 2. The anatomy-prediction loss weight is set to $\lambda^{(1)}_a=\lambda^{(2)}_a=0.1$. To study the effect of decoder guidance, we sweep the acoustic-loss weight over $\lambda^{(2)}_x \in \{0,0.02,0.1,1.0\}$ while keeping all other hyperparameters fixed.

The encoder's architecture is a Conformer \cite{conformer} that takes a mel-spectrogram as input and outputs the motor trajectories as well as the anatomy vector. We use a bidirectional LSTM \cite{lstm} at the output of the Conformer, concatenating the forward and backward final cell states followed by a linear projection to predict the anatomy vector. The decoder is also a Conformer. It takes the motor trajectories as input and is conditioned by the anatomy vector through FiLM conditioning layers \cite{film} at the output of each Conformer block. Both the encoder and decoder have six Conformer blocks, a model dimension of 144, four attention heads, and a convolution kernel size of 31. We train all models with the Adam optimizer \cite{kingma15_adam} with learning rate $5 \times 10^{-4}$, $\beta_1 = 0.5$, $\beta_2 = 0.999$, gradient clipping value of $20.0$, and batches of constant total duration, with $2.67$ minutes of utterances per batch. We train for 60 iterations for the baselines, and for 30 iterations for our proposed system. We do this to compare systems trained for the same amount of optimizer steps, as our system has twice as many training steps per iteration due to the two phases of training.

Our model outputs 22-dimensional motor trajectories, corresponding to 19 vocal-tract parameters and three glottal parameters: pitch, subglottal pressure, and lower glottal fold displacement. The remaining glottal parameters are either computed from these predicted parameters or fixed to constant values. The MixNet baseline instead predicts 30-dimensional motor trajectories, following \cite{sun22c_interspeech}. The anatomy vector has 13 dimensions, described in \cite{sun22b_interspeech}. All model outputs are constrained to $[-1,1]$ using a $\tanh$ nonlinearity, and the motor-trajectory and anatomy losses are computed in this normalized space. Motor parameters are then linearly rescaled to the anatomy-specific VTL parameter ranges computed internally by VTL.

\subsection{Evaluation Metrics}

To evaluate the quality of the synthesized utterances generated from the articulatory trajectories and anatomy vectors predicted by the models, we use metrics for intelligibility, acoustic fidelity, and articulatory agreement. For intelligibility and acoustic fidelity, we report word error rate (WER), short-time objective intelligibility (STOI) \cite{stoi}, mel-cepstral distortion (MCD) \cite{mcd}, and log-F0 root mean squared error (RMSE). WER is computed by passing the synthesized utterances through the Whisper-small \cite{whisper} automatic speech recognition model and comparing the resulting transcript with the ground-truth transcription. On the original test recordings, the same recognizer obtains 12.5\% WER. For MCD, we compute the mel cepstral coefficients using Pysptk \cite{pysptk, sptk} and use Dynamic Time Warping to align reference and hypothesis frames. For log-F0 RMSE, we compute pitch using praat-parselmouth \cite{parselmouth}.

To measure the articulatory agreement of the inferred motor trajectories, we compute their correlation with the EMA recordings of the HPRC utterances. Following \cite{sun22c_interspeech}, we use the VTL function that determines the movement of a chosen simulated EMA recording site on the vocal tract from the motor trajectories, and compute correlations with the corresponding EMA recording sites in the HPRC dataset. We then average the signed correlation values across utterances and recording sites. 

\subsection{Baselines}

As baselines, we use the system of Sun et al. \cite{sun22c_interspeech}, implemented both with a Conformer model and with their application-specific MixNet architecture. For the proposed decoder-guided system, we report a sweep over $\lambda^{(2)}_x$. The case $\lambda^{(2)}_x=0$ removes the decoder acoustic loss and is therefore treated as an ablation rather than as a separate baseline.

We also report TensorTract 2 \cite{tensortract2} as an additional reference system. However, because this is a single-speaker model which does not output the VTL anatomy vector used in our speaker-adapted VTL synthesis pipeline, it is not directly comparable to the VTL-only copy-synthesis systems.

\begin{table}[!b]
\centering
\caption{HPRC-on-HPRC results. WER, MCD, and log-F0 RMSE are lower-is-better; STOI and EMA correlation are higher-is-better.}
\label{tab:hprc_results}
\footnotesize
\setlength{\tabcolsep}{2.0pt}
\renewcommand{\arraystretch}{1.02}
\begin{tabular*}{\columnwidth}{@{\extracolsep{\fill}}lccccc@{}}
\toprule
System & \shortstack{WER (\%)\\$\downarrow$} & \shortstack{STOI\\$\uparrow$} & \shortstack{MCD\\$\downarrow$} & \shortstack{log-F0\\RMSE\\$\downarrow$} & \shortstack{EMA\\Corr.\\$\uparrow$} \\
\midrule
TT2 ref. & 49.9 & 0.537 & 9.035 & 0.173 & 0.374 \\
\midrule
Sun Conf. & 74.7 & 0.719 & 7.024 & 0.122 & 0.289 \\
Sun MixNet & 62.6 & 0.750 & 6.813 & \textbf{0.081} & 0.156 \\
\midrule
Ours, $\lambda^{(2)}_x=1.0$ & \textbf{43.7} & 0.809 & 5.903 & 0.094 & 0.251 \\
Ours, $\lambda^{(2)}_x=0.1$ & 43.9 & \textbf{0.815} & \textbf{5.771} & 0.106 & 0.260 \\
Ours, $\lambda^{(2)}_x=0.02$ & 57.4 & 0.767 & 6.182 & 0.105 & 0.268 \\
Ours, $\lambda^{(2)}_x=0.0$ & 77.6 & 0.724 & 6.633 & 0.116 & \textbf{0.291} \\
\bottomrule
\end{tabular*}
\end{table}

\section{Results}
\label{sec:results}

\subsection{Main Results}
Table~\ref{tab:hprc_results} reports the main results on HPRC. Compared to the Conformer baseline, our decoder-guided system with $\lambda^{(2)}_x=0.1$ reduces WER from 74.7\% to 43.9\%, increases STOI from 0.719 to 0.815, and reduces MCD from 7.024 to 5.771. This improvement in acoustic quality and intelligibility comes with a decrease in mean EMA correlation from 0.289 to 0.260.

Compared with the MixNet baseline, the same system improves WER, STOI, MCD, and EMA correlation, although MixNet obtains the best log-F0 RMSE. 

The TensorTract 2 \cite{tensortract2} baseline presents the best EMA correlation of all the systems, and competitive intelligibility in terms of WER. However, since it is not doing speaker-dependent copy synthesis, the MCD and STOI metrics are poor. One possible explanation for its higher EMA correlation is that TensorTract 2 is trained on pseudo-babble trajectories designed to remain anatomically plausible, which may favor higher agreement with EMA measurements. However, because the system differs substantially from the VTL-only copy-synthesis systems, this comparison should be interpreted cautiously.

\subsection{Effect of decoder acoustic-loss weight}

\begin{figure}[!t]
    \centering
    \includegraphics[width=\columnwidth]{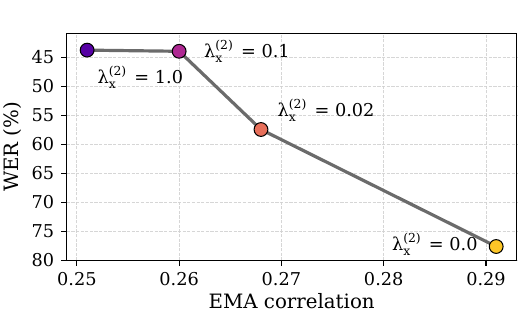}
    \caption{Trade-off between WER and mean EMA correlation for different values of decoder acoustic-loss weight $\lambda^{(2)}_x$. The WER axis is inverted, so points closer to the upper-right corner are preferable. Increasing $\lambda^{(2)}_x$ improves intelligibility but tends to reduce agreement with the measured EMA trajectories.}
    \label{fig:lambda_tradeoff}
\end{figure}

Figure~\ref{fig:lambda_tradeoff} analyzes the effect of the decoder acoustic-loss weight $\lambda^{(2)}_x$. With $\lambda^{(2)}_x=0$, the system obtains the highest EMA correlation among the proposed systems, but has poor intelligibility with a WER of 77.6\%. Increasing $\lambda^{(2)}_x$ to 0.02 improves WER to 57.4\%, while reducing EMA correlation to 0.268. Further gains occur at $\lambda^{(2)}_x=0.1$, where WER drops to 43.9\% while EMA correlation drops to 0.260. Increasing the weight further to $\lambda^{(2)}_x=1.0$ gives almost no additional WER improvement, but further decreases EMA correlation.

This indicates that, in this setting, moderate decoder guidance provides most of the acoustic benefit. All of the $\lambda^{(2)}_x$ sweep settings use the same noise schedule and iteration count, making this trend our main evidence for the trade-off. At $\lambda^{(2)}_x=0.1$ versus 0, EMA correlation decreases for seven of eight speakers.

\subsection{EMA correlation controls}

To assess whether the observed EMA correlations are above the level of chance, we evaluated two controls. First, we paired reference EMA trajectories with predictions from utterances with different prompts from the same speaker at the same speaking rate. We selected the set of pairs giving the highest mismatch correlation on the Conformer baseline and reused it across the $\lambda^{(2)}_x$ sweep. Mismatched predictions were stretched or compressed in time by linear interpolation to match their references. This yielded mean correlations of 0.006--0.011. 

Second, we circularly shifted predictions relative to their correct references. Averaging all nonzero shifts gave correlations close to zero. We also tried to separately select the shift for each utterance giving the highest mean correlation across the 12 EMA dimensions. This shift was shared across dimensions and had to be at least 250 ms from the correct alignment in either circular direction. Even with this selection, averaged correlations across utterances and dimensions remained below 0.139.

\subsection{EMA tracking-site analysis}

\begin{figure}[!t]
    \centering
    \includegraphics[width=\columnwidth]{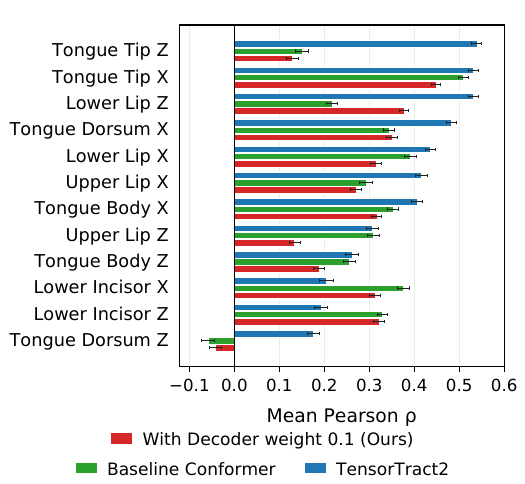}
    \caption{Dimension-wise EMA Pearson correlation comparison on HPRC at decoder acoustic-loss weight $\lambda^{(2)}_x=0.1$. Bars show the mean Pearson correlation for each EMA dimension, with 95\% confidence intervals. At this operating point the decoder-guided system tracks the baseline closely across most dimensions, with the residual degradation concentrated on a small number of sites.}
    \label{fig:ema_dimension_corr}
    
\end{figure}

To better analyze the loss of EMA correlation between the baselines and our system, we provide a dimension-wise breakdown of the EMA correlations in Figure~\ref{fig:ema_dimension_corr}. For clarity, the plotted comparison is restricted to the decoder-guided model at $\lambda^{(2)}_x=0.1$, the encoder-only Conformer baseline, and TensorTract 2, matching the systems emphasized in the main analysis. The EMA tracking points are ranked by correlation with the TensorTract 2 system.

We can first see that the correlation achieved with some EMA tracking points by TensorTract 2 is not consistent with the correlations achieved by the baseline and our decoder-guided system. EMA tracking points such as ``Tongue Tip Z'' present good TensorTract 2 correlation and poor correlation with other systems. On the other hand, some tracking points are better correlated with the baseline or our system, such as ``Lower Incisor X''.

Comparing the baseline with our decoder-guided system at $\lambda^{(2)}_x=0.1$, the reduction in average correlation is not uniform across tracking points. Most dimensions remain close to the baseline, and at some points, such as ``Lower Lip Z'', our system even correlates more strongly than the baseline. The residual degradation is instead concentrated at a small number of sites, most prominently ``Upper Lip Z'', with milder decreases at points such as ``Lower Lip X''.


\section{Conclusion}

In this work, we proposed a decoder-guided and speaker-dependent ACS system to improve the acoustic faithfulness as well as intelligibility of the synthesized utterances compared to the baseline. By evaluating on a dataset of utterances paired with EMA tracking, we observed that our proposed system improved intelligibility and quality of the synthesized utterance as measured by WER, MCD and STOI metrics, alongside a moderate decrease in correlation with the EMA trajectories. This result is consistent with the many-to-one nature of articulatory synthesis, where the system can infer articulatory trajectories that yield high-quality speech synthesis without necessarily reproducing the original speaker's measured articulatory movements. A per-tracking-point analysis further showed that this loss of correlation was concentrated at a small number of tracking points, most prominently the upper lip, while most dimensions remained close to the baseline.

Our results use one seed per setting and the same eight English speakers in training and testing. Future work should seek to validate our findings across seeds, unseen speakers, and EMA datasets in other languages. It also remains to be investigated whether EMA recordings available during training can be leveraged to develop ACS systems that achieve both high synthesis intelligibility and strong correlation with the reference articulatory trajectories.


\section*{Acknowledgment}
\textbf{Generative AI use:} The authors used OpenAI ChatGPT to assist with software coding, discussion and refinement of research ideas, formulation of sentences throughout the manuscript (including the Introduction, Related Work, Method, Experimental Setup, and Results sections), and proofreading and polishing. The tool was used as an assistant for drafting, editing, and code support. All AI-assisted output was reviewed, edited, and verified by the authors, who remain fully responsible for the final content, results, and conclusions of the paper.

\clearpage
\IEEEtriggeratref{16}

\end{document}